\documentclass[a4paper,11pt]{article}
\usepackage{pos}

\title{Conference Highlights: Electroweak Probes}

\author*[a]{Akihiko Monnai}

\affiliation[a]{Department of General Education, Faculty of Engineering, Osaka Institute of Technology, \\
Osaka 535-8585, Japan}

\emailAdd{akihiko.monnai@oit.ac.jp}

\abstract{
Electroweak probes provide access to the dynamical and static properties of the hot and dense QCD matter created in relativistic nuclear collisions owing to their penetrating nature. I highlight and summarize recent theoretical and experimental results for photons, leptons, and weak bosons in this contribution. I also discuss their impacts on several key issues in the heavy-ion community, including the production mechanisms of direct photons and dileptons, the interplay of jets and photons, the initial strong magnetic field, the non-equilibrium dynamics from the glasma to the hydrodynamic stages, the QCD phase structure, and the jet-medium interactions.
}

\FullConference{13th International Conference on Hard and Electromagnetic Probes of High-Energy Nuclear Collisions (HardProbes2026)\\
21-26 June 2026\\
Nashville, Tennessee, USA\\}

\begin{document}
\maketitle

\section{Introduction}

\begin{figure}[htb]
\centering
\includegraphics[bb=0 0 582 278,width=5.0in]{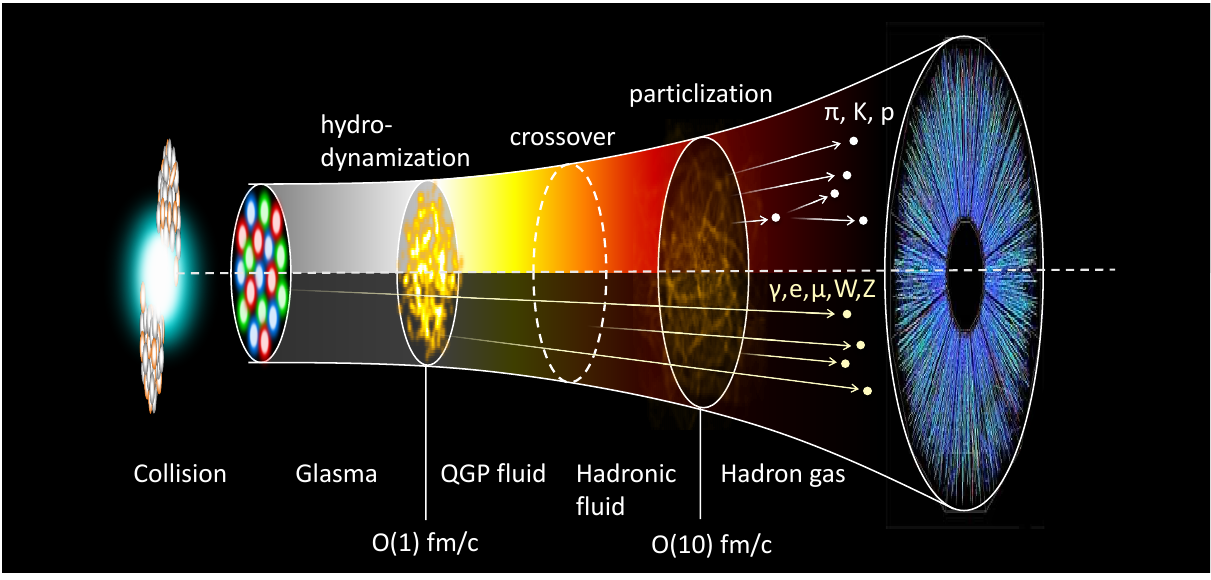}
\caption{A schematic of the spacetime evolution of a relativistic nuclear collision; the system is opaque to low-momentum hadrons and transparent to electroweak probes.}
\label{fig:intro}
\end{figure}

Little Bangs at relativistic nuclear colliders have provided a powerful and unique way to explore the quark-gluon plasma (QGP), a high-temperature phase of QCD matter. The BNL Relativistic Heavy Ion Collider (RHIC) and the CERN Large Hadron Collider (LHC) have established that the QGP is characterized by nearly perfect fluidity, while non-equilibrium processes play important roles during its formation. High-energy nuclear collisions are often described by the hybrid models with several stages on different time scales: color glass condensate before the collision, early-time pre-equilibrium dynamics before $\tau\sim \mathcal{O}(1)$ fm/$c$, intermediate hydrodynamic evolution across the quark-hadron crossover, and late-stage hadronic transport after $\tau \sim \mathcal{O}(10)$ fm/$c$ (Fig.~\ref{fig:intro}). Low-momentum hadrons decouple from the strongly interacting medium in the late stages. The spectra and anisotropic flow of hadrons thus retain an imprint of the QGP dynamics, but allow only indirect access to the details of how the system evolves in time because the medium is opaque to strongly interacting particles.

Electroweak probes, \textit{i.e.}, photons, leptons, and weak bosons, on the other hand, can penetrate through the medium because it is largely transparent to electromagnetic and weak interactions \cite{Shuryak:1978ij,Kajantie:1981wg,McLerran:1984ay}. Those observables can be more sensitive to the dynamical evolution of the earlier stages of nuclear collisions. The mechanisms behind their production, however, have not yet been fully understood and the discrepancies, such as the photon puzzle, persist (see, for example, Refs.~\cite{David:2019wpt,Geurts:2022xmk,Monnai:2022hfs} for recent reviews). It would thus be pivotal to first understand the observed data with the same accuracy as that of the hadronic counterpart. Once quantified, the electroweak probes would provide answers to some of the key questions in the heavy-ion community, such as effects of the strong electromagnetic fields in nuclear collisions, non-equilibrium processes that lead to fluidity, jet contributions to photon radiation, medium responses to jets, and exploration of the QCD phase diagram.

In this contribution, I summarize and highlight some of the recent progress on electroweak probes presented at the 13th International Conference on Hard and Electromagnetic Probes of High-Energy Nuclear Collisions.

\section{Highlights}

\subsection{Direct photons and dileptons}

\begin{figure}[tb]
\centering
\includegraphics[height=2.1in]{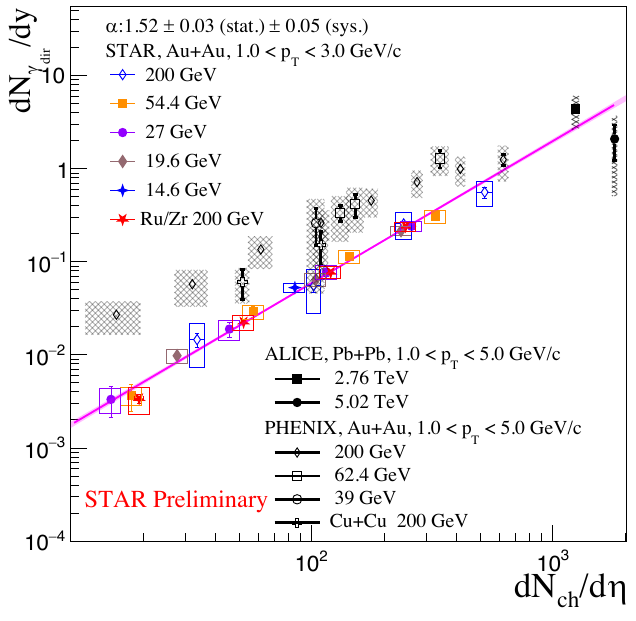}\ \ \
\includegraphics[height=2.1in]{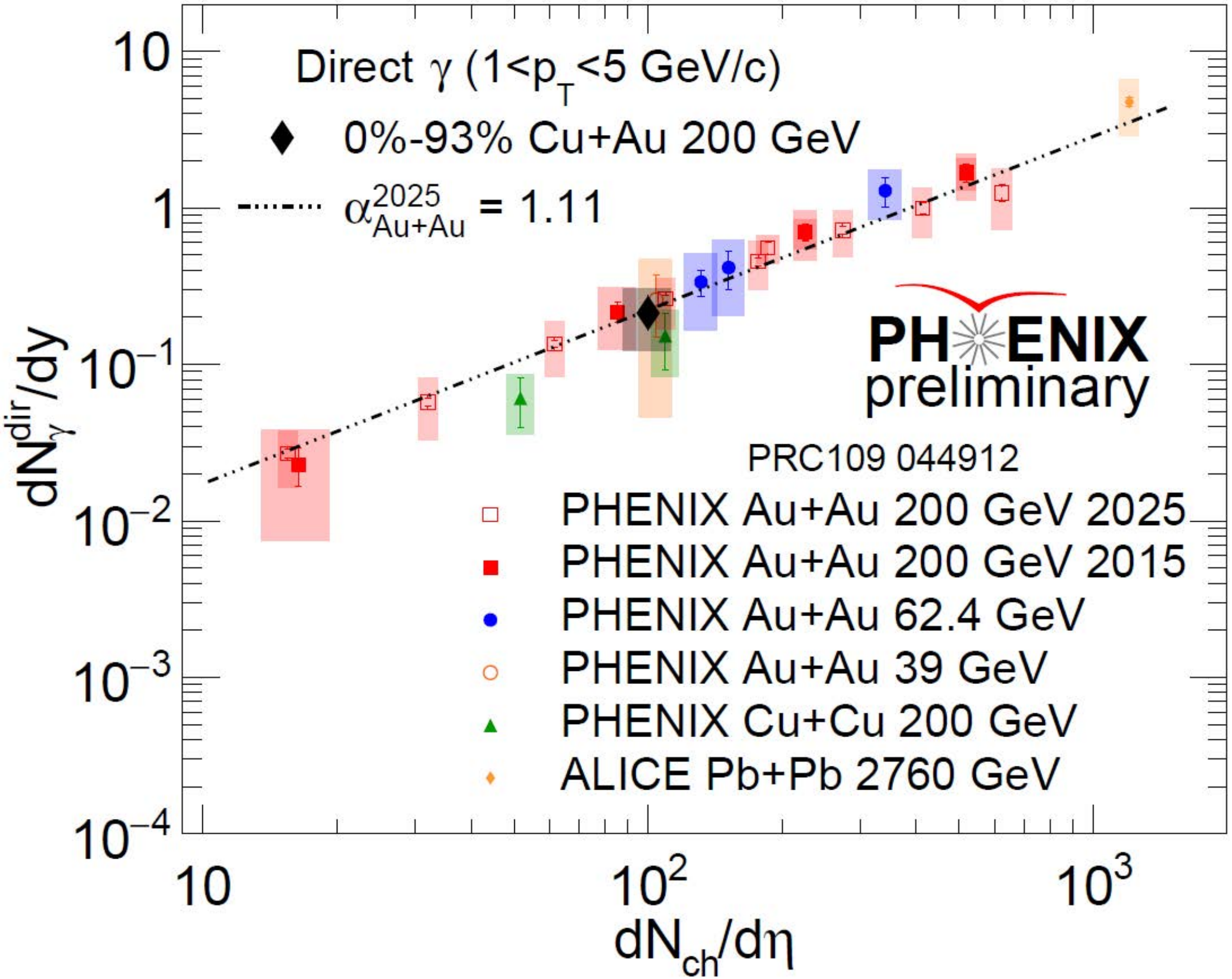}
\caption{The power-law scaling of direct photon yields and multiplicities. (Left) STAR preliminary results for isobar collisions. (Figure from Ref.~\cite{Bao:HP2026}.) (Right) PHENIX preliminary results for Cu+Au collisions. (Figure from Ref.~\cite{Guo:HP2026}, CC BY 4.0.)}
\label{fig:photon_scaling}
\end{figure}

Direct photons are the photons directly produced from the system during its spacetime evolution, excluding decay contributions. The observed yields of direct photons are known to scale with the multiplicities of charged hadrons as $dN_\gamma ^\mathrm{dir}/dy\propto(dN_\mathrm{ch}/d\eta)^\alpha$ for different collision energies and centralities. The STAR Collaboration has measured direct photons in the isobar (Ru+Ru and Zr+Zr) collisions at $\sqrt{s_{NN}}=200$ GeV and found that they follow the power-law scaling at $\alpha = 1.52 \pm 0.03 \mathrm{(stat)} \pm 0.05 \mathrm{(sys)}$ (Fig.~\ref{fig:photon_scaling} (left)) \cite{Bao:HP2026}. The analysis of Cu+Au collisions by the PHENIX Collaboration indicates that the yields of this asymmetric system are consistent with the power-law scaling of Au+Au collisions with $\alpha = 1.11 \pm 0.02 \mathrm{(stat)} {}^{+0.09}_{-0.08} \mathrm{(sys)}$ (Fig.~\ref{fig:photon_scaling} (right)) \cite{Guo:HP2026,PHENIX:2022rsx}. The tension between the exponents from the two collaborations awaits clarification.

\begin{figure}[tb]
\centering
\includegraphics[height=2.3in]{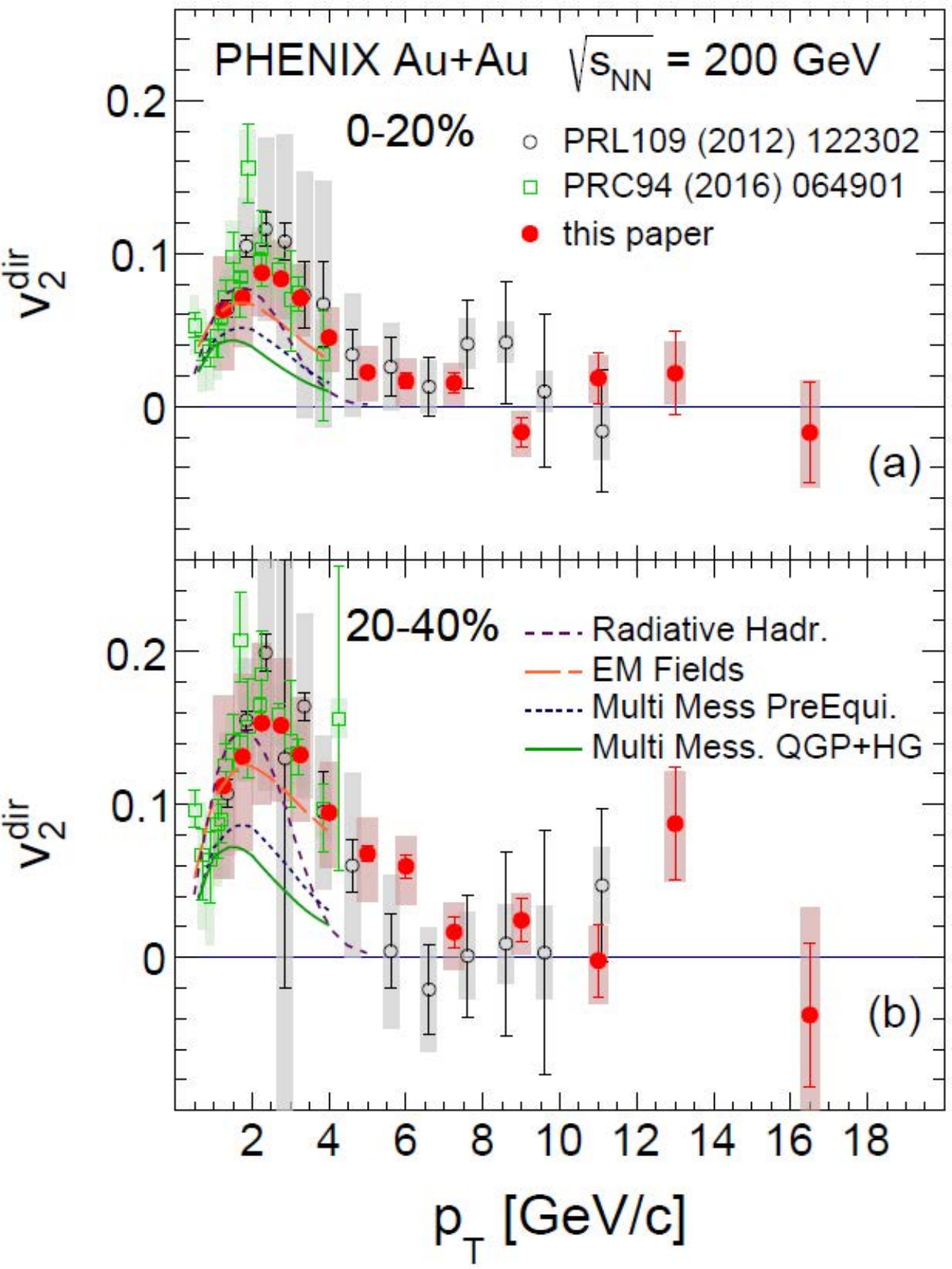}\ \ \
\includegraphics[height=2.0in]{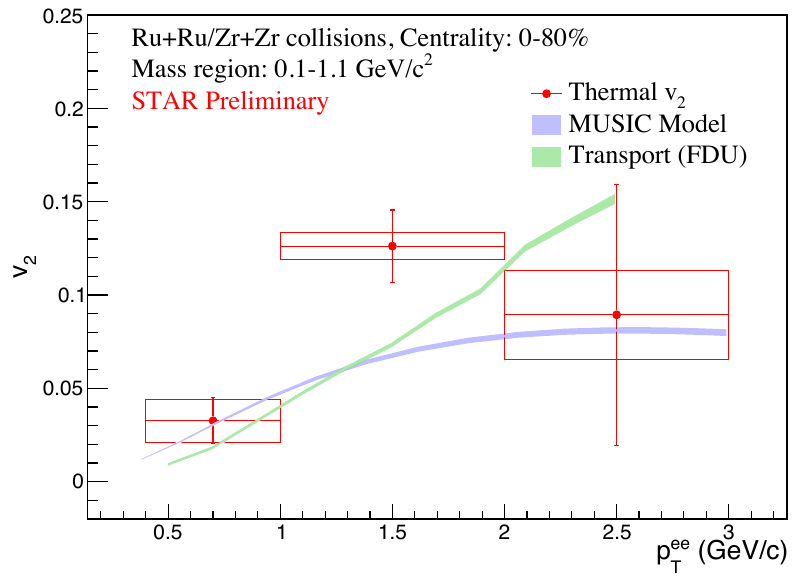}
\caption{(Left) Direct photon $v_2$ for Au+Au collisions measured by PHENIX. (Figure from Ref.~\cite{Guo:HP2026}, CC BY 4.0.) (Right) Thermal dilepton $v_2$ for the isobar collisions measured by STAR. (Figure from Ref.~\cite{Bao:HP2026}.)}
\label{fig:v2}
\end{figure}

Elliptic flow $v_2$ of electroweak probes is a unique observable because the history of azimuthal momentum anisotropy development is encoded in it. PHENIX has presented a new measurement of direct photon $v_2$ in Au+Au collisions at $\sqrt{s_{NN}}=200$ GeV \cite{Guo:HP2026,PHENIX:2025ejr}, which still poses a challenge for theoretical model interpretations known as the photon puzzle (Fig.~\ref{fig:v2} (left)). STAR has reported the first measurement of thermal dielectron $v_2$ in the isobar collisions at $\sqrt{s_{NN}}=200$ GeV (Fig.~\ref{fig:v2} (right)) \cite{Bao:HP2026}. A positive $v_2$, which is roughly compatible with hydrodynamic and transport calculations, is observed.

The slope of the invariant mass spectrum of thermal dileptons can be used as a clean thermometer unaffected by collective flow effects. The effective temperature extracted by PHENIX from the fit to the intermediate mass region (IMR) indicates $T=282 \pm 38 \mathrm{(stat)} \pm 33 \mathrm{(sys)}$ MeV for Au+Au collisions at $\sqrt{s_{NN}}=200$ GeV (0-93\%) \cite{Mitrankov:HP2026}. The heavy flavor contributions are constrained by the measured distance of closest approach (DCA). The result shows a slight increase from the cases in low energy collisions at the SPS. The ALICE Collaboration at the LHC has shown the dilepton spectra for Pb+Pb collisions at $\sqrt{s_{NN}}=5.36$ TeV, and the temperature extraction is awaited \cite{Jung:HP2026}.

The sPHENIX Collaboration has measured isolated prompt photons in $p$+$p$ collisions at $\sqrt{s}=200$ GeV \cite{Bennett:HP2026,sPHENIX:2026zet}, with an extended transverse energy range of $12<E_T<32$ GeV with improved statistical precision compared with the previous PHENIX measurement \cite{PHENIX:2012jgx}. This provides the baseline for the measurements of heavy-ion and light-ion collisions.

\subsection{Photons and jets}

\begin{figure}[tb]
\centering
\includegraphics[height=1.9in]{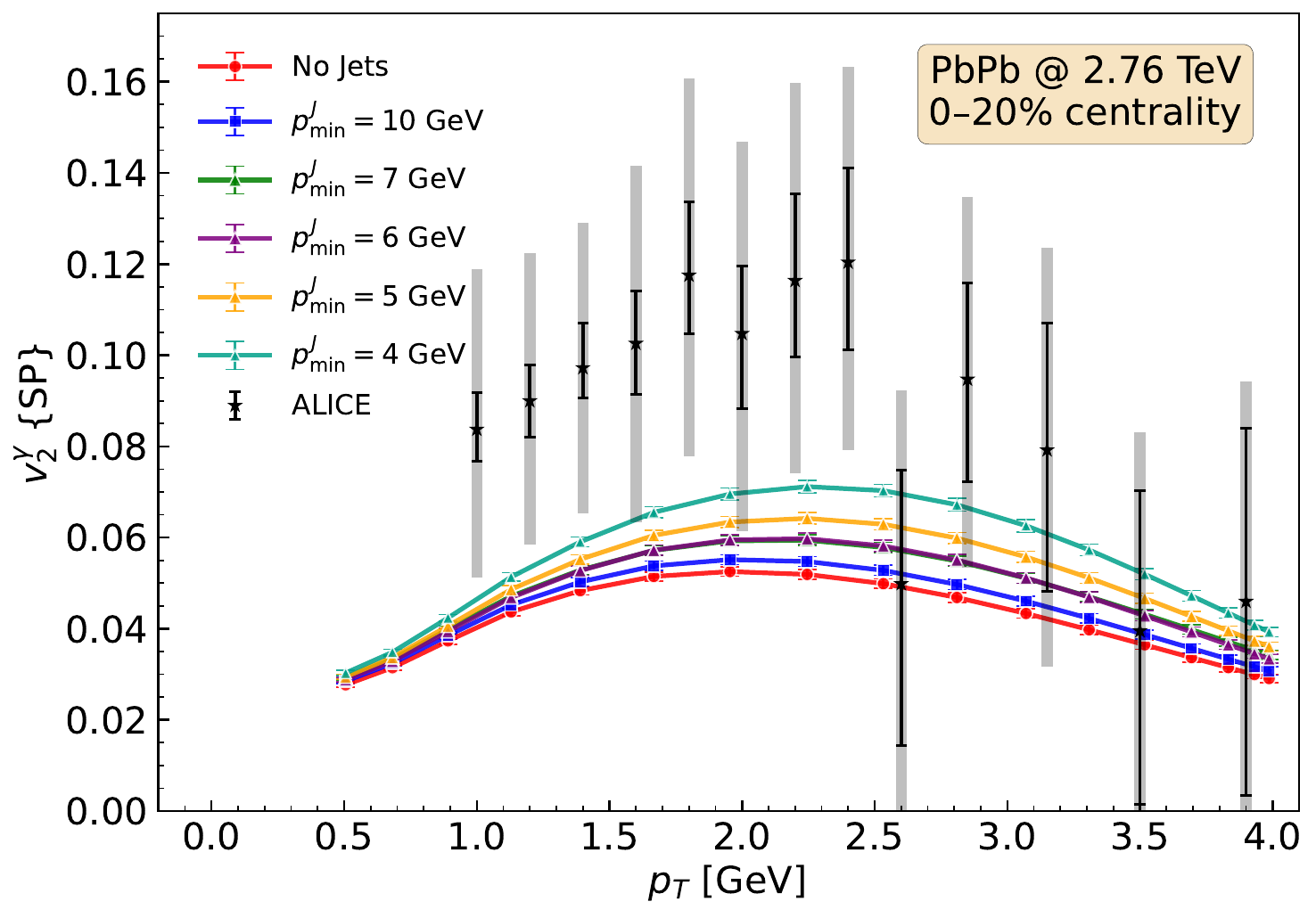}\ \ \
\includegraphics[height=1.9in]{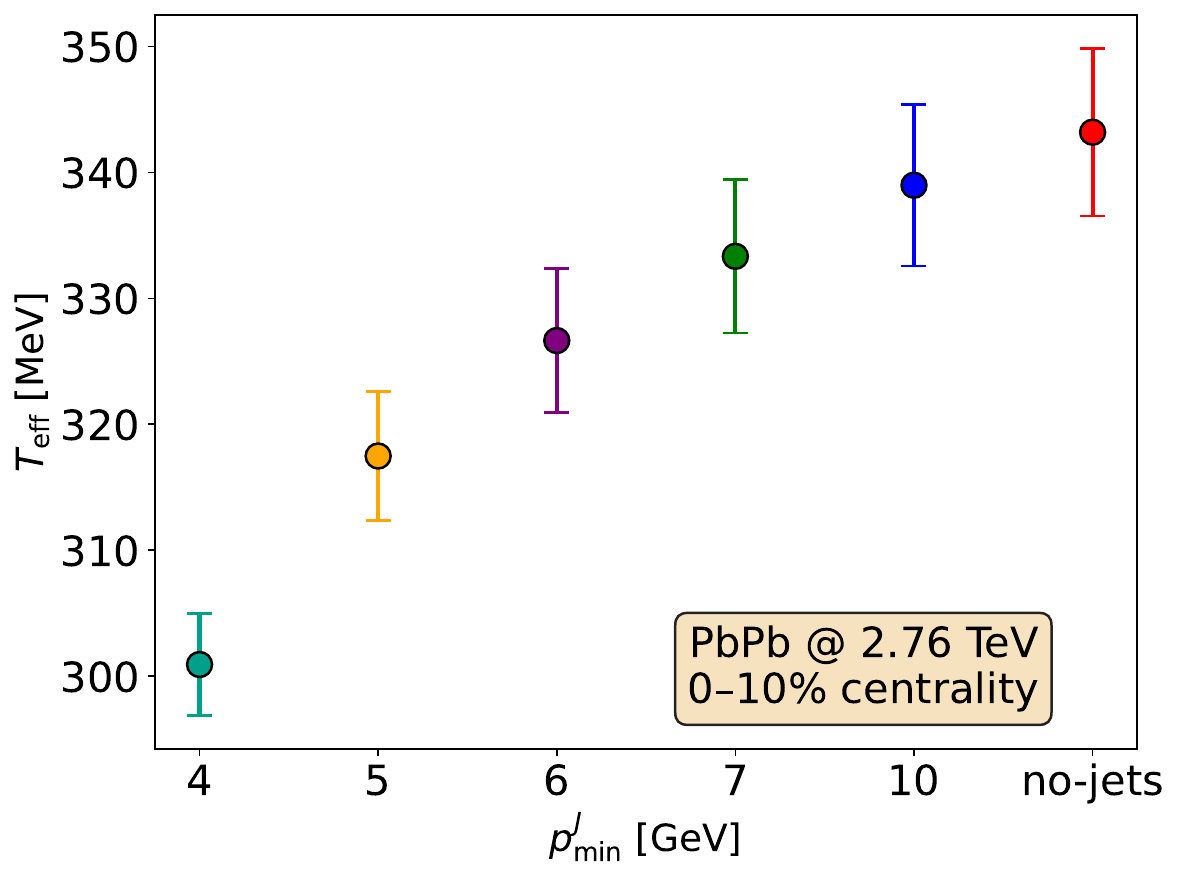}
\caption{(Left) Direct photon $v_2$  and (right) effective temperature extracted from the dilepton spectra including the mini-jet corrections to hydrodynamic evolution. (Figures from Refs.~\cite{Banerjee:HP2026,Banerjee:2026hlm}.)}
\label{fig:minijet}
\end{figure}

The mini-jets can have an impact on the direct photon production in various ways. Since they heat the medium up, their presence can lead to modification of the medium evolution. This has been shown in hydrodynamic model simulations for Pb+Pb collisions at  $\sqrt{s_{NN}}=2.76$ TeV \cite{Banerjee:HP2026,Banerjee:2026hlm}. Direct photon $v_2$ is found to be enhanced because a smaller shear viscosity-to-entropy ratio $\eta/s$ is required to reproduce the hadronic observables when more jets are taken into account, which tends to mitigate the photon $v_2$ puzzle (Fig.~\ref{fig:minijet} (left)). On the other hand, direct photon spectra are suppressed because of the smaller initial energy densities in the hydrodynamic sector. The modification of the initial conditions leads to suppression of the effective temperature extracted from the slope analysis of the dilepton spectrum (Fig.~\ref{fig:minijet} (right)).

The jets themselves can directly contribute to the photon emission through interactions with the QCD matter. Medium-induced photons are estimated using the Improved Opacity Expansion method, which will be of importance for building a QCD+QED shower \cite{Neher:HP2026}. Also, a new framework of jet-medium photon production with a higher-twist treatment has been developed aiming for implementation in the Monte Carlo event generator JETSMITH \cite{Vujanovic:HP2026,Kumar:2025egh}. It is expected to allow for quantifying quark equilibration in the system.

\subsection{Electromagnetic fields}

A strong magnetic field is expected to be created by the spectators in off-central high-energy heavy-ion collisions. This can leave imprints on experimental observables, including electroweak probes. The effects of the magnetic field on direct photons are being investigated by numerical estimations based on a (3+1)-dimensional magnetohydrodynamic model \cite{Benoit:2025amn} for Au+Au collisions at $\sqrt{s_{NN}}=200$ GeV using the QGP photon emission rate with electromagnetic field corrections \cite{Benoit:HP2026}. The results hint that direct photon $v_2$ can be modified in the presence of magnetic fields, while the magnitude of the effect depends on the electric conductivity $\sigma$ in the hot and dense medium. 

$Z$ bosons are proposed as a magnetometer in nuclear collisions \cite{Sun:2021joa}. They are produced only at the collision and decay early into dimuons, which will be exposed to the initial magnetic fields in the case of off-central heavy-ion collisions. The presence of the fields can affect the reconstruction of the invariant mass distributions. The analysis is being performed for Pb+Pb and $p$+$p$ collisions at $\sqrt{s_{NN}}=5.02$~TeV by the CMS Collaboration \cite{Huang:HP2026}. 

ALICE has reported vector meson polarization in $p$+$p$ collisions at $\sqrt{s}=13.6$~TeV and O+O collisions at $\sqrt{s_{NN}}=5.36$~TeV \cite{Oida:HP2026}. A hint of transverse J/$\psi$ polarization is observed in the O+O collisions, showing a different trend compared with the Pb+Pb collisions \cite{ALICE:2020iev}. The polarization can be affected by hadronization, spin-orbit coupling, and magnetic fields.

\subsection{Non-equilibrium dynamics}

\begin{figure}[tb]
\centering
\includegraphics[height=2.2in]{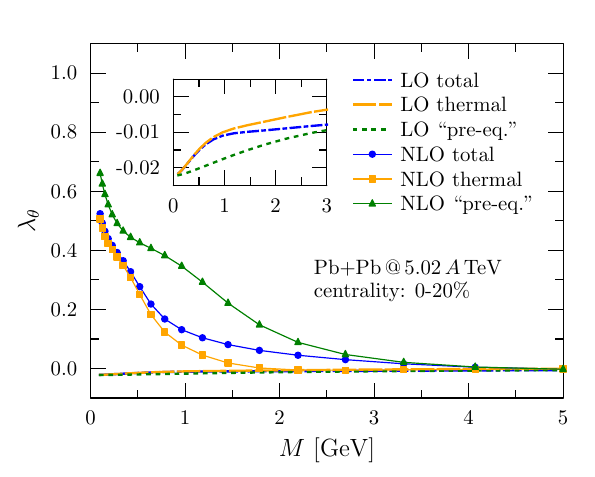}\ \ \
\includegraphics[height=2.2in]{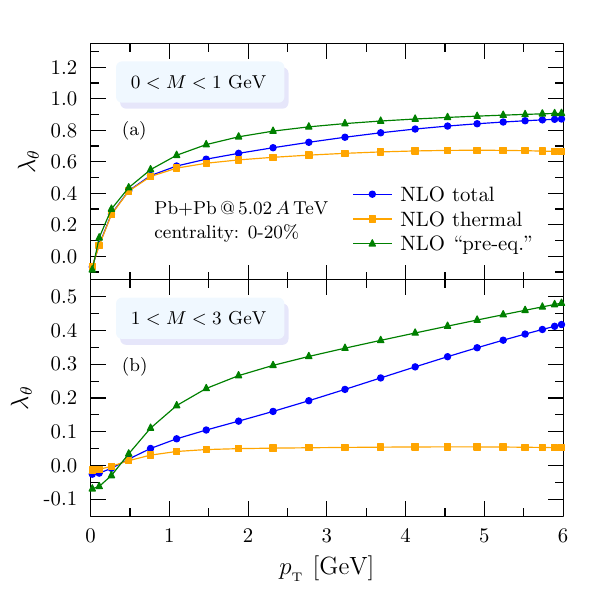}
\caption{The polarization of dileptons as a function of (left) the invariant mass $M$, and (right) the transverse momentum $p_T$. (Figures from Refs.~\cite{Gale:HP2026, Wu:2024vyc}.)}
\label{fig:preeq_dilepton}
\end{figure}

Electroweak probes can be sensitive to non-equilibrium dynamics in relativistic nuclear collisions, including pre-equilibrium evolution towards hydrodynamization. Dilepton polarization has been calculated in the hybrid model of K{\o}MP{\o}ST, MUSIC, and UrQMD, which describe pre-equilibrium, hydrodynamic, and transport phases, respectively, for Pb+Pb collisions at $\sqrt{s_{NN}}=5.02$~TeV \cite{Gale:HP2026,Wu:2024vyc}. Figure~\ref{fig:preeq_dilepton} shows the polarization $\lambda_\theta$ defined in the angular distribution $dN/d^4Kd\Omega_l \propto 1 + \lambda_\theta \cos^2\theta_l+...$ in the helicity frame. The next-to-leading order corrections are essential at the qualitative level. The polarization in the pre-equilibrium stage tends to be larger than that in the hydrodynamic stage, and leaves an imprint in the total results especially in the $p_T$ dependence of $\lambda_\theta$ around the invariant mass window $1<M<3$ GeV. This indicates that the observable may serve as a probe to study the pre-equilibrium stage.

The dissipative processes in the hydrodynamic stage also influence the emission of photons and dileptons. The off-equilibrium thermal photon emission rate is often estimated using the phase-space distribution from the 14-moment approximation. It has been shown in the estimations for a massless gas with the boost-invariant flow that visible differences can appear in the photon momentum anisotropy and local photon yields when the exact solution of the Boltzmann equation is used \cite{Brito:HP2026}. It implies that non-hydrodynamic corrections are relevant for thermal photon production.

\subsection{QCD phase diagram}

One of the important goals in QCD physics is the elucidation of the phase structure, including the first-order phase transition and the critical end point. The first-order phase transition, if it exists, can modify the electroweak probes. Dilepton yields are estimated in a hybrid model of SMASH and vHLLE, where the former takes account of both pre- and post-hydrodynamic evolution, for Au+Au collisions at lower collision energies using the equation of state model Ising-2DTExS \cite{Goes-Hirayama:HP2026,Goes-Hirayama:2026ueh}. The results show dilepton enhancement up to around 7\% near $\sqrt{s_{NN}}=4$~GeV when the critical point at $\mu_B=0.4$ GeV is included. The effective temperature $T_\mathrm{eff}$ exhibits a slight enhancement but does not show significant differences.

The HADES Collaboration at the GSI has been exploring baryon-rich regions of the phase diagram \cite{HADES:2019auv}. The effective temperature from dilepton measurements in Ag+Ag collisions at $\sqrt{s_{NN}}=2.55$~GeV is reported as $T_\mathrm{eff}=82.2 \pm 0.6 \mathrm{(stat)} \pm 2.5 \mathrm{(sys)}$ MeV \cite{Kim:HP2026}. Model estimations suggest that this corresponds to the baryon chemical potential above $800$ MeV. The thermal dielectron $v_2$ has also been measured and is found to be consistent with zero, which is consistent with the interpretation that thermal radiation occurs before the shadowing builds up.

\subsection{Weak bosons}

A parton jet passing through the QCD medium can induce a negative wake in the direction opposite to the jet. $Z$ bosons produced back-to-back with the jet can be a clean tag for it because they are colorless, do not involve neutrinos in the leptonic decay unlike $W$ bosons, and do not require complex isolation unlike photons. CMS reported a reduction of hadronic yield in the $Z$-going direction, which is consistent with a negative wake, in central Pb+Pb collisions at $\sqrt{s_{NN}}=5.02$~TeV in comparison to the $p$+$p$ reference \cite{CMS:2025dua}. It has been found that the signal is not observed in $p$+Pb collisions at $\sqrt{s_{NN}}=8.16$~TeV \cite{Devereaux:HP2026,CMS:2026wld}, which is consistent with the lack of jet quenching.

CMS has also presented energy-weighted correlations in $\Delta R$, which corresponds to angular differences, over all particle pairs in $Z$-tagged events in Pb+Pb collisions at $\sqrt{s_{NN}}=5.02$~TeV \cite{White:HP2026,CMS:2025jam}. Harder track selection ($p_T^\mathrm{ch}$> 4 GeV) is found to lead to stronger suppression of the correlations compared with those in $p$+$p$ collisions, possibly because hard fragments are depleted. Applications to O+O and Ne+Ne collisions are awaited.

\section{Summary and outlook}

Electroweak probes are key to addressing important questions in the physics of the hot and dense QCD matter. Several advances were reported at the conference:

\begin{itemize}
    \item[(i)] New results of the collider experiments were presented, including the power-law scaling of direct photon yields, the elliptic flow of direct photons and thermal dileptons, and the effective temperatures from dilepton spectra. Those are essential for understanding the properties of nuclear collisions as they are closely related to the bulk medium formation and the momentum anisotropy development. 
    
    \item[(ii)] The interplay between jets and direct photons was studied. The presence of mini-jets in the hydrodynamic model is found to increase direct photon $v_2$ and reduce the effective temperature through retuning of the model parameters for the bulk medium. The frameworks to describe jet-medium photons are also being established. The inclusion of jet-medium photon production in the hydrodynamic model can be an interesting prospect. 

    \item[(iii)] The strong magnetic field in heavy-ion collisions has attracted the attention of the community recently. The relativistic magnetohydrodynamic simulations hint that direct photon $v_2$ can be sensitive to the magnetic field and electric conductivity. The strong field might also be quantified through the early decay of $Z$ bosons. The hint of $J/\psi$ polarization observed in O+O collisions may also carry information regarding the magnetic field.

    \item[(iv)] Electroweak probes can directly probe the non-hydrodynamic sectors in nuclear collisions. The polarization of dileptons was shown to be a signal of the pre-equilibrium stage that can remain significant after time evolution. Also, the viscous photon emission rate was shown to exhibit different momentum dependence when non-hydrodynamic contributions are included. This implies that observables such as thermal photon $v_2$ can be sensitive to such corrections.

    \item[(v)] The finite-density region of the QCD phase diagram has been a long-standing challenge. It was shown in hybrid simulations that the presence of the critical point and first-order phase transition may enhance dileptons slightly. An experimental analysis of the effective temperature from dilepton spectra suggests that a large baryon chemical potential may be achieved in low energy nuclear collisions.

    \item[(vi)] $Z$ bosons are a useful tag for jets. A signal consistent with the negative wake in the backward direction of a parton jet is observed in Pb+Pb collisions but not in $p$+Pb collisions, which is in line with jet quenching observations. Also, the measured energy-weighted correlations exhibit suppression in Pb+Pb collisions. This is consistent with depletion of hard fragments.
\end{itemize}

\begin{acknowledgments}
The author thanks the participants of Hard Probes 2026 for fruitful discussions. This work was supported by JSPS KAKENHI Grant Number JP24K07030. 
\end{acknowledgments}

\end{document}